# CNN-Based Surrogate Prediction of MRI RF Field Maps from RF Coil Configuration Parameters: A Feasibility Study

Yunkun Zhao[1], Xiaoliang Zhang[1,2*]

[1]Department of Biomedical Engineering, [2]Department of Electrical and Computer Engineering, State University of New York at Buffalo, Buffalo, NY 14260, USA

*Corresponding author

Xiaoliang Zhang, Ph.D.

215E Bonner Hall

Department of Biomedical Engineering

State University of New York at Buffalo

Buffalo, NY 14260

USA

Email: xzhang89@buffalo.edu

# Abstract

Full-wave electromagnetic simulation is central to MRI radiofrequency (RF) coil design, but repeated simulation across coil positions, operating frequencies, and loading conditions can substantially increase the time required for design screening. This study evaluates a convolutional neural network (CNN) surrogate for predicting three-dimensional B1+ and B1− magnitude maps from RF coil configuration parameters and phantom property channels. The dataset was generated in CST Studio Suite using a Hugo human head phantom and a MATLAB/Python field export workflow. The CNN was trained to predict B1+ and B1− distributions normalized by the square root of accepted power ($\mu T/\sqrt{W}$), using CST fields as the reference. The final model was a 3D FiLM residual U-Net with scalar conditioning for coil configuration variables and volumetric channels for spatial coordinates and phantom properties. On the validation set, the CNN achieved a full volume RMSE of 0.0975 and a brain ROI RMSE of 0.0281. On the 500-case test set, the mean full volume RMSE and brain ROI RMSE were 0.0955 and 0.0255, respectively. A pointwise multilayer perceptron (MLP) baseline produced higher errors, supporting the benefit of preserving the three-dimensional spatial distribution of the RF field. Complete CNN prediction required 3.17 ± 0.16 s per single coil case, compared with approximately 20 to 30 min for a CST field simulation on the same workstation, corresponding to an estimated 380 to 570 times faster B1 field generation. A decoupled two-coil evaluation preserved the overall spatial field pattern but underestimated $B_1$ magnitudes in high-amplitude regions near the coil elements. These results support the feasibility of rapid CNN prediction of B1 field distributions within the evaluated coil and loading conditions; extension to additional anatomies, coil geometries, and experimental measurements remains necessary.

# 1. Introduction

Electromagnetic simulation is widely used to evaluate MRI RF coil performance before fabrication or experimental testing [1-6]. For a given coil geometry and loading condition, full-wave simulation provides spatially resolved estimates of transmit and receive magnetic fields, electric fields, and power deposition [7-16]. These outputs are particularly important at high and ultrahigh field strengths, where RF wavelength effects, tissue loading, and coil-sample interactions can produce complex field distributions [17-23]. In this setting, a full B1 field map is often more informative than a scalar metric because it preserves the spatial variation that determines coverage, penetration, and regional excitation performance [24-29].

Simulation-based design becomes inefficient when large parameter sweeps are required. Coil placement, distance from the subject, angular orientation, tuning state, and operating frequency may all affect the resulting B1 distribution. Evaluating these factors with a full electromagnetic solver for every candidate configuration is computationally expensive and time consuming, especially during early design screening [30-36]. A surrogate model that rapidly estimates the resulting field distribution could therefore assist iterative coil design by reducing the number of full simulations required before selecting candidate geometries for detailed analysis. The prediction task considered in this study differs from conventional scalar regression [37-40]. The desired output is a pair of three-dimensional B1 magnitude volumes, corresponding to transmit B1 (B1+) and receive B1 (B1-), by the square root of accepted power. Such field maps have strong spatial structure: neighboring voxels are correlated, local gradients appear near conductors and tissue interfaces, and anatomically relevant regions may require different accuracy emphasis than background regions [41, 42]. A surrogate model for this application should therefore account for both coil-level conditions and volumetric spatial context.

Artificial intelligence and deep learning have been increasingly applied to computationally intensive problems in MRI, including image reconstruction and RF-related field estimation, demonstrating their ability to learn complex mappings from high-dimensional data [43-50]. These advances also motivate the use of deep learning as a surrogate modeling approach for electromagnetic field prediction, for which convolutional architectures are particularly attractive because they can exploit the spatial structure of three-dimensional field distributions [51]. A 3D CNN can process gridded inputs, learn local and multiscale spatial features, and produce field maps with the same spatial organization as the reference simulation [52, 53]. In this work, scalar coil-configuration variables were combined with spatial coordinate channels and phantom-related voxel/property channels to predict B1+ and B1- volumes. The use of phantom channels is important because it establishes an input representation that is compatible with future datasets containing different anatomical or material distributions, even though the present evaluation used a single Hugo head phantom.

Despite these advances, direct prediction of complete three-dimensional B1+ and B1− distributions from RF coil configuration and tissue property information remains relatively unexplored. The objective of this work was to evaluate whether a CNN surrogate can reproduce CST reference B1 field maps under controlled loading conditions. The primary comparison was between CNN predictions and CST reference fields. A pointwise MLP was included as a supporting comparison to assess the benefit of preserving the three-dimensional spatial organization of the RF field.

## 2. Methods

### 2.1 Electromagnetic simulation dataset

The overall simulation, post-processing, training, and evaluation workflow is summarized in Figure 1. The simulation dataset was generated in CST Studio Suite (Dassault Systèmes, Paris, France) using a MATLAB/Python automation workflow. Numerical simulations were performed with the CST time-domain full-wave solver, which solves transient electromagnetic fields using the finite-integration framework [54]. The RF coil was modeled as a single planar circular copper surface loop with an 80 mm outer diameter and a 6.35 mm conductor width, and the loaded simulations used the Hugo human head phantom. For each sampled configuration, the coil pose and tuning capacitance were updated, the CST model was regenerated, and the resonance condition was identified from the simulated S11 response. Field monitors were then assigned at the corresponding operating frequency, and the exported electromagnetic fields were post-processed in MATLAB to calculate B1+ and B1- magnitude maps.

Latin Hypercube sampling was used to vary the coil placement relative to the head phantom [55]. The coil was positioned tangentially along the outer contour of the head, with a coil to head distance of approximately 1 to 5 cm and positions distributed around the head contour. The operating frequency was adjusted by changing the coil tuning capacitance and was retained as a scalar model input together with the coil position parameters. Additional simulation information, including resonance frequency, accepted power, reflection coefficient, and full coil pose, was retained for traceability and later analysis; tuning capacitance was retained in the metadata but was not used as a CNN input.

The electromagnetic fields were exported on a uniform 2 mm three-dimensional grid over a sub-volume encompassing the head phantom and the surrounding near-field region. The export region was selected to include both the local field variation near the coil and the brain region used for region of interest (ROI)-based evaluation. The exported H-field components were converted to accepted-power-normalized B1+ and B1- magnitude maps, which were assembled as paired volumetric targets for CNN training and evaluation.

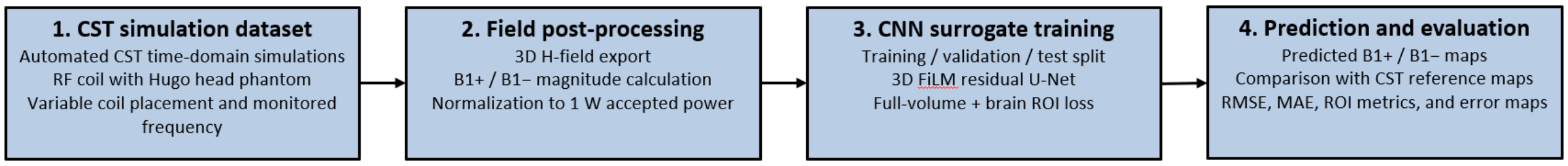

***Figure 1.*** *Simulation and learning workflow. CST simulation, B1 field post processing, CNN training, and prediction evaluation were integrated to develop and assess the RF field prediction model.*

## 2.2 Field post-processing and model input representation

For B1 post-processing, the circularly polarized transmit and receive components were calculated from the exported transverse H-field components as $B1+ \propto |Hx + iHy|/2$ and $B1- \propto |Hx - iHy|/2$, followed by conversion to microtesla [56]. The B1 maps were normalized by the square root of accepted power and then scaled using a global factor derived from the training set for stable network training; predictions were restored to physical units before quantitative evaluation. The spatial CNN input consisted of three normalized coordinate maps and three phantom property maps representing the body mask, relative permittivity, and conductivity. Four scalar coil conditions were normalized separately and used for FiLM conditioning rather than as convolutional input. Although only one Hugo head phantom was used in the present dataset, the phantom property maps preserve anatomical and electrical property information and allow the same input format to be extended to additional head models in future studies.

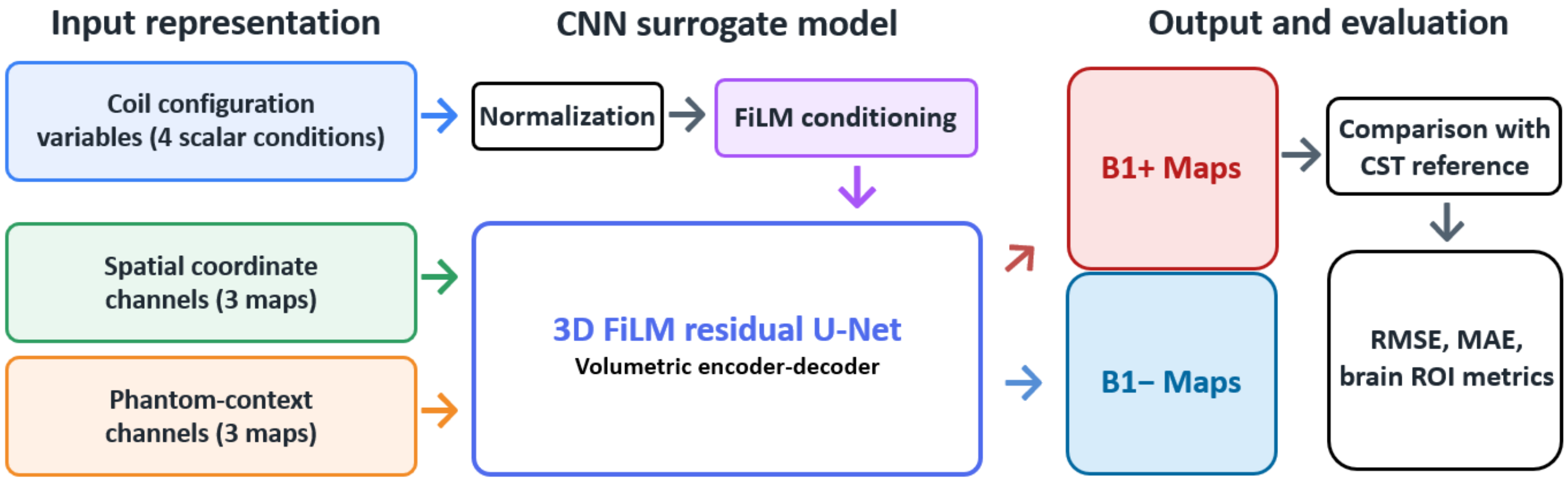

***Figure 2**. CNN model inputs and outputs. Four scalar coil configuration variables were used for FiLM conditioning, while spatial coordinate and phantom property maps were provided to the 3D residual U-Net. The network predicted B1+ and B1− maps for comparison with CST reference fields. The four scalar conditions represented axial coil position, angular position around the head, coil-to-head distance, and operating frequency.*

## 2.3 CNN model and supporting pointwise MLP baseline

The CNN input structure and FiLM-conditioned prediction pathway are illustrated in Figure 2. The primary surrogate model was implemented as a three-dimensional FiLM residual U-Net [52, 53, 57]. The U-Net backbone was used to capture multi-scale volumetric field structure, while FiLM conditioning introduced the scalar coil-configuration variables into the feature representation. This design allowed the network to combine spatial information from coordinate and phantom-related channels with configuration-dependent modulation from the coil placement and operating-frequency inputs. The network followed an encoder-decoder structure with residual convolutional blocks and skip connections. Downsampling layers encoded progressively larger spatial contexts, and the decoder reconstructed the two-channel volumetric output corresponding to B1+ and B1-. FiLM modulation was applied within the residual blocks to condition the learned features on the scalar input variables. The final model contained 1,585,442 trainable parameters.

A pointwise MLP was implemented as a supporting baseline to assess the benefit of volumetric spatial modeling. The baseline predicted B1+ and B1- values at sampled spatial locations using coordinate, coil-condition, and fixed phantom-property features. The network consisted of four hidden layers with GELU activation and contained 51,330 trainable parameters [58]. During training, point samples were drawn from both the full volume and the brain ROI to provide a comparable ROI-aware learning setting. The MLP was used as a simple reference model rather than as an optimized competing surrogate.

## 2.4 Training objective and evaluation metrics

The principal dataset, input, target, and model characteristics are summarized in Table 1. The dataset was divided into training, validation, and test subsets using an 80/10/10 split. The CNN was trained using a combined mean squared error (MSE) loss comprising a full volume term and a brain ROI term weighted by 3.0; the ROI mask contained 147,536 voxels. Training used the Adam optimizer with an initial learning rate of $1 \times 10^{-3}$, zero weight decay, a batch size of 1, and a maximum of 50 epochs. The final run used a random seed of 42 and PyTorch/CUDA on an NVIDIA GeForce RTX 3070 GPU with 8 GB memory. Training required approximately 17 h 46 min, and the checkpoint with the lowest validation loss was selected for evaluation.

Model performance was assessed by comparing predicted B1 maps with CST reference maps in the original exported coordinate system. Metrics were calculated after restoring predictions to physical units. For each case, RMSE and MAE were calculated jointly over B1+ and B1− voxels across the full exported volume. Brain ROI metrics used the same calculation restricted to the binary brain mask. Test set means were calculated as arithmetic means across the 500 individual cases. Representative B1 maps and absolute error maps were used to examine the spatial distribution of residual differences. For the two-coil evaluation, Pearson correlation coefficients were additionally calculated over the pooled B1+ and B1− voxels for the full volume and brain ROI.

## 2.5 Computational timing

Complete CNN prediction time was measured for 20 randomly selected single coil cases using the same workstation used for CST simulation. Each timing measurement included model initialization, checkpoint loading, CUDA inference, and output saving. For comparison, a conventional CST field simulation in the same workflow typically required approximately 20 to 30 min per configuration; coil tuning and model preparation were not included in this CST timing estimate.

***Table 1. Dataset and model configuration summary.***

| Item | Value | Notes |
| --- | --- | --- |
| Dataset size | 5000 simulation samples | Training/validation/test = 4000/500/500 |
| Phantom | Hugo human head phantom | Phantom voxel/property channels included in model input |
| Model condition variables | Coil position along the head contour, coil to head distance, operating frequency | Operating frequency adjusted through tuning capacitance; tuning capacitance retained as metadata but excluded from CNN input |
| Target | B1+ and B1− magnitude maps | Normalized by the square root of accepted power, $\mu T/\sqrt{W}$ |
| Target shape | (2, 101, 106, 91) | B1+ and B1− channels |
| CNN model | 3D FiLM residual U-Net | 1,585,442 trainable parameters |
| MLP baseline | Pointwise MLP | 51,330 trainable parameters |
| Brain ROI mask | 147,536 voxels | Used for the brain ROI loss term and ROI evaluation |

## 3. Results

### 3.1 CNN prediction accuracy

On the validation set, the CNN achieved a full volume RMSE of 0.0975 and a full volume MAE of 0.0274. Within the brain ROI, the corresponding RMSE and MAE were 0.0281 and 0.0211, respectively. On the independent 500 case test set, the CNN achieved a mean full volume RMSE of 0.0955 and a mean brain ROI RMSE of 0.0255. The corresponding mean full volume and brain ROI MAE values were 0.0263 and 0.0194, respectively. These results show consistent agreement between the CNN predictions and CST reference B1 maps for coil configurations not used during training. The lower brain ROI error is consistent with the additional ROI weighting used during training.

Representative CNN prediction examples are shown in Figures 3 and 4. For each case, the CST-derived reference map, CNN-predicted map, and absolute error map are displayed using matched slice locations. The reference and prediction maps are presented with identical colorbar limits to allow direct visual comparison, while the error maps are shown with a separate absolute-error scale. Spatial error maps were used to assess the regional distribution of CNN prediction errors beyond the aggregate RMSE and MAE values. As shown in Figures 3 and 4, the absolute error maps identified residual discrepancies between the CNN predictions and CST-derived reference maps for both median-error and high-error test cases. These maps complement the scalar metrics by showing whether prediction errors are spatially diffuse or concentrated near high-gradient regions, tissue interfaces, or the brain ROI.

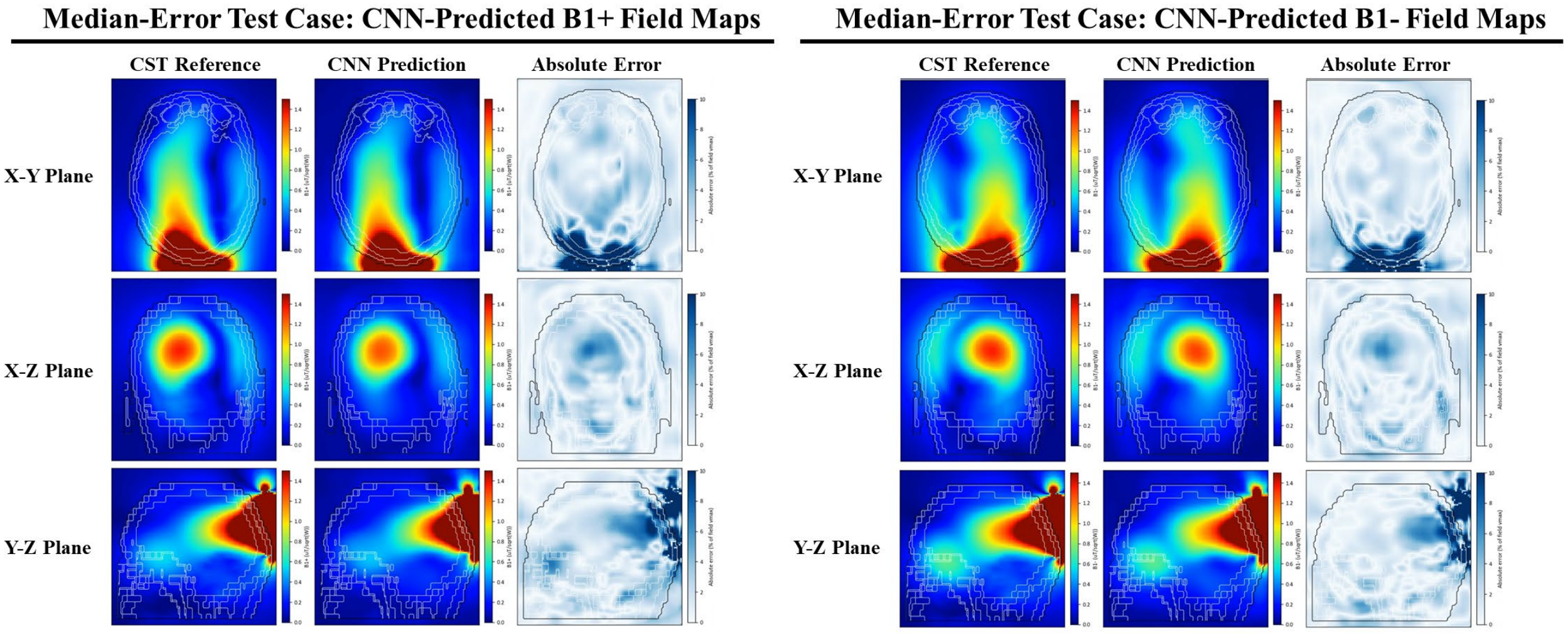

***Figure 3.*** *Representative test case near the median test set RMSE. CST reference maps, CNN predictions, and absolute error maps are shown for $B1+$ and $B1-$ in matched X-Y, X-Z, and Y-Z planes. Reference and prediction maps use identical color limits, while the error maps use a separate absolute error scale.*

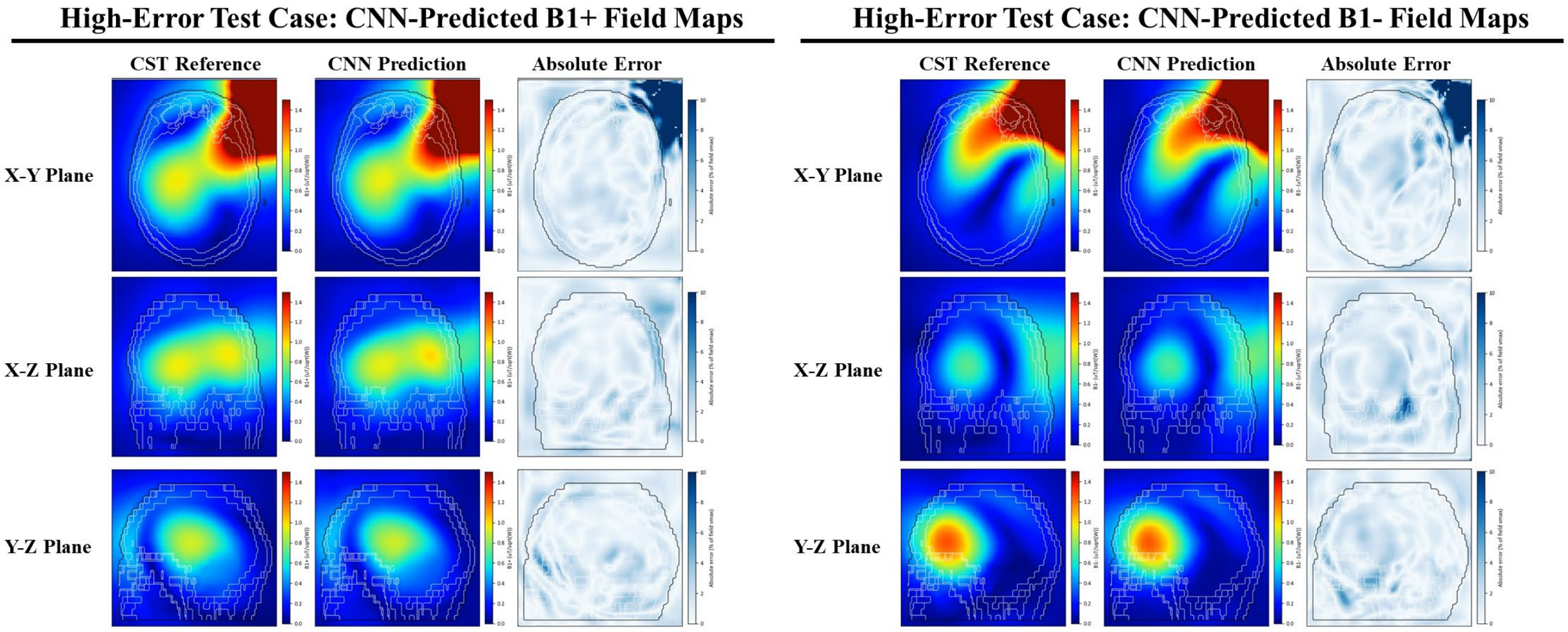

***Figure 4.*** *Representative test case from the high RMSE range of the test set. CST reference maps, CNN predictions, and absolute error maps are shown for $B1+$ and $B1-$ in matched X-Y, X-Z, and Y-Z planes. Reference and prediction maps use identical color limits, while the error maps use a separate absolute error scale.*

Individual test case errors are shown in Figure 5. The full volume RMSE distribution increased gradually with a higher error tail, while brain ROI RMSE remained lower for most cases with localized increases in selected configurations. The median full volume RMSE was 0.0962 (interquartile range, 0.0764 to 0.1162), and the median brain ROI RMSE was 0.0215 (interquartile range, 0.0178 to 0.0268). These distributions provide a case level view of prediction performance beyond the mean values reported in Table 2, which summarizes the quantitative CNN performance for full-volume and brain ROI prediction. The validation metrics correspond to the selected model checkpoint, while the test-set metrics summarize final evaluation on unseen samples.

***Table 2.*** *CNN performance against CST reference B1 maps.*

| Metric | CNN value | Evaluation |
| --- | --- | --- |
| Validation full volume RMSE | 0.0975 | Validation set |
| Validation full volume MAE | 0.0274 | Validation set |
| Validation brain ROI RMSE | 0.0281 | Validation set |
| Validation brain ROI MAE | 0.0211 | Validation set |
| Test mean full volume RMSE | 0.0955 | Test set |
| Test mean full volume MAE | 0.0263 | Test set |
| Test mean brain ROI RMSE | 0.0255 | Test set |
| Test mean brain ROI MAE | 0.0194 | Test set |

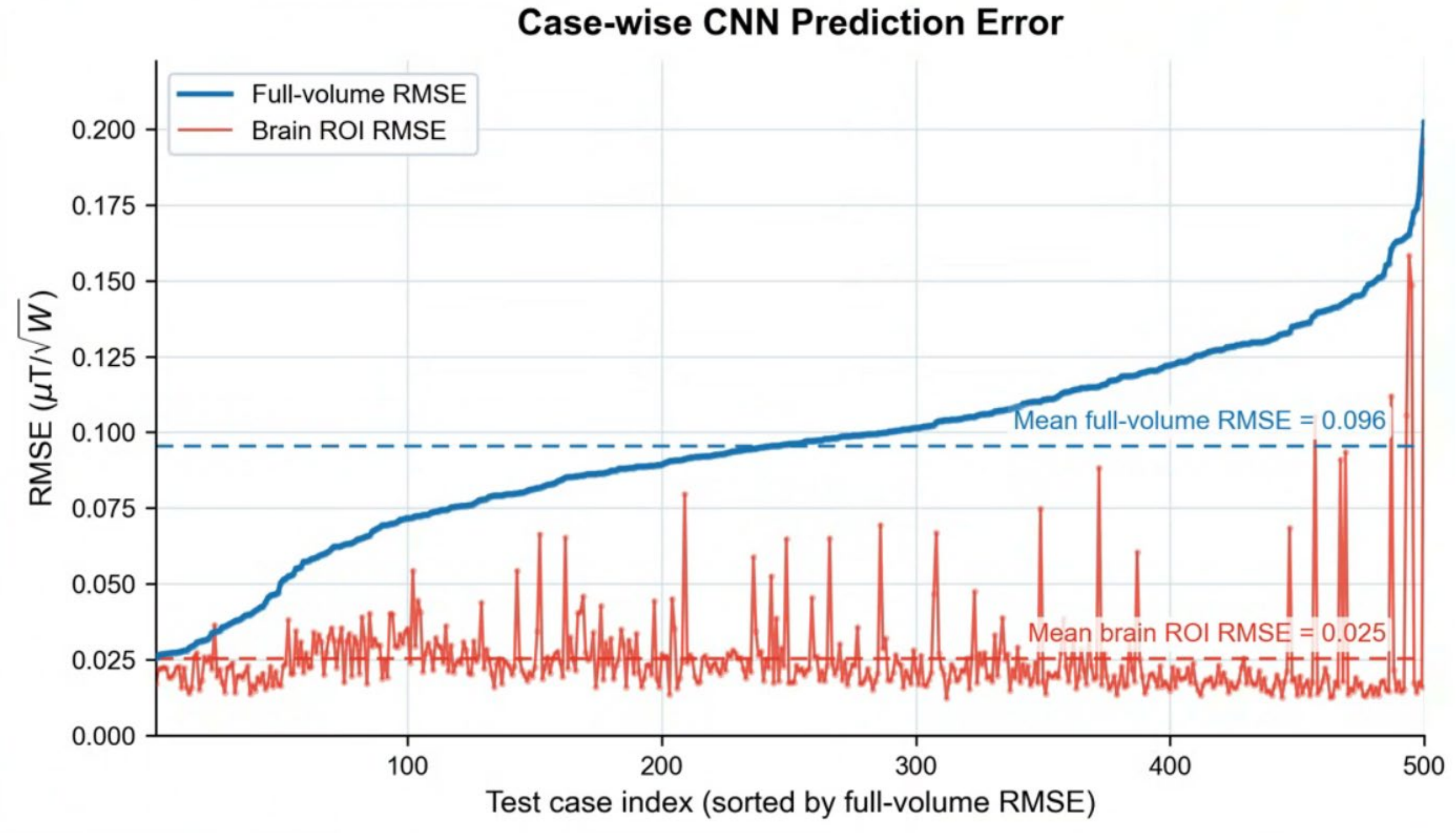

***Figure 5.*** *Individual test case CNN prediction error. Full volume and brain ROI RMSE are shown for test cases sorted by full volume RMSE. Dashed lines indicate the mean values across the test set.*

## 3.2 Supporting MLP comparison

The pointwise MLP baseline produced higher prediction errors than the CNN. Validation full volume and brain ROI RMSE were 0.1177 and 0.0576 for the MLP, compared with 0.0975 and 0.0281 for the CNN. On the same 500 case test set, the CNN reduced the mean full volume RMSE from 0.1435 to 0.0955 and the mean brain ROI RMSE from 0.0467 to 0.0255, corresponding to reductions of 33.4% and 45.4%, respectively. Test RMSE and MAE values are summarized in Table 3. The MLP was used as a supporting reference rather than as a comprehensive comparison of alternative prediction methods.

Table 3. Supporting comparison between MLP and CNN on the 500 case test set.

| Metric | MLP | CNN | Relative reduction |
| --- | --- | --- | --- |
| Test mean full volume RMSE | 0.1435 | 0.0955 | 33.4% |
| Test mean brain ROI RMSE | 0.0467 | 0.0255 | 45.4% |
| Test mean full volume MAE | 0.0466 | 0.0263 | 43.6% |
| Test mean brain ROI MAE | 0.0356 | 0.0194 | 45.5% |

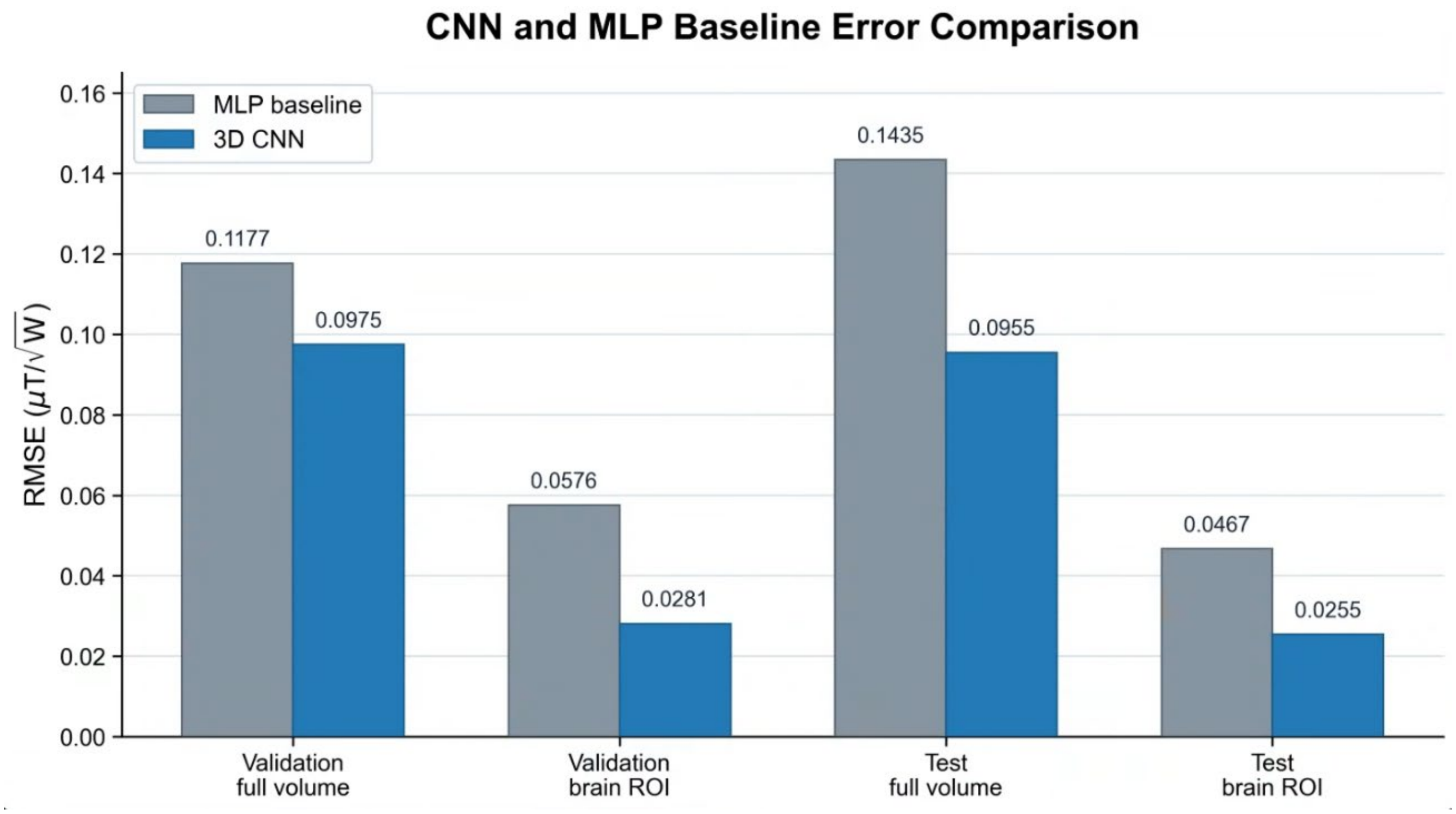

***Figure 6.** Supporting MLP baseline comparison. Validation and test set RMSE values are compared between the MLP baseline and the 3D CNN for the full volume and brain ROI.*

### 3.3 Computational efficiency

Across 20 randomly selected single coil cases, complete CNN prediction required 3.17 ± 0.16 s (mean ± SD), with a median of 3.12 s and a range of 2.96 to 3.56 s. A CST field simulation on the same workstation typically required approximately 20 to 30 min per configuration, excluding coil tuning and model preparation. Based on these workflow times, the trained CNN provided an estimated 380 to 570 times faster generation of B1 field maps.

### 3.4 Extension to decoupled coil configurations

The trained CNN was also evaluated in a decoupled two coil configuration without additional array training. Each coil element was treated as independently driven and electromagnetically decoupled, and the combined B1 magnitude maps were formed from the corresponding single coil predictions using the same normalization convention as the CST comparison.

The two-coil result preserved the overall spatial field pattern, with pooled full volume and brain ROI correlations of 0.9551 and 0.9800, respectively. The pooled full volume RMSE was 0.4800 $\mu T/\sqrt{W}$, whereas the brain ROI RMSE was 0.0874 $\mu T/\sqrt{W}$. The larger full volume error was mainly associated with underestimation of high RF field regions near the coil elements. These results support approximate use of the model under the decoupled coil assumption, while indicating that prediction of complex B1 fields with relative phase information would be required for rigorous combination of multi element transmit fields.

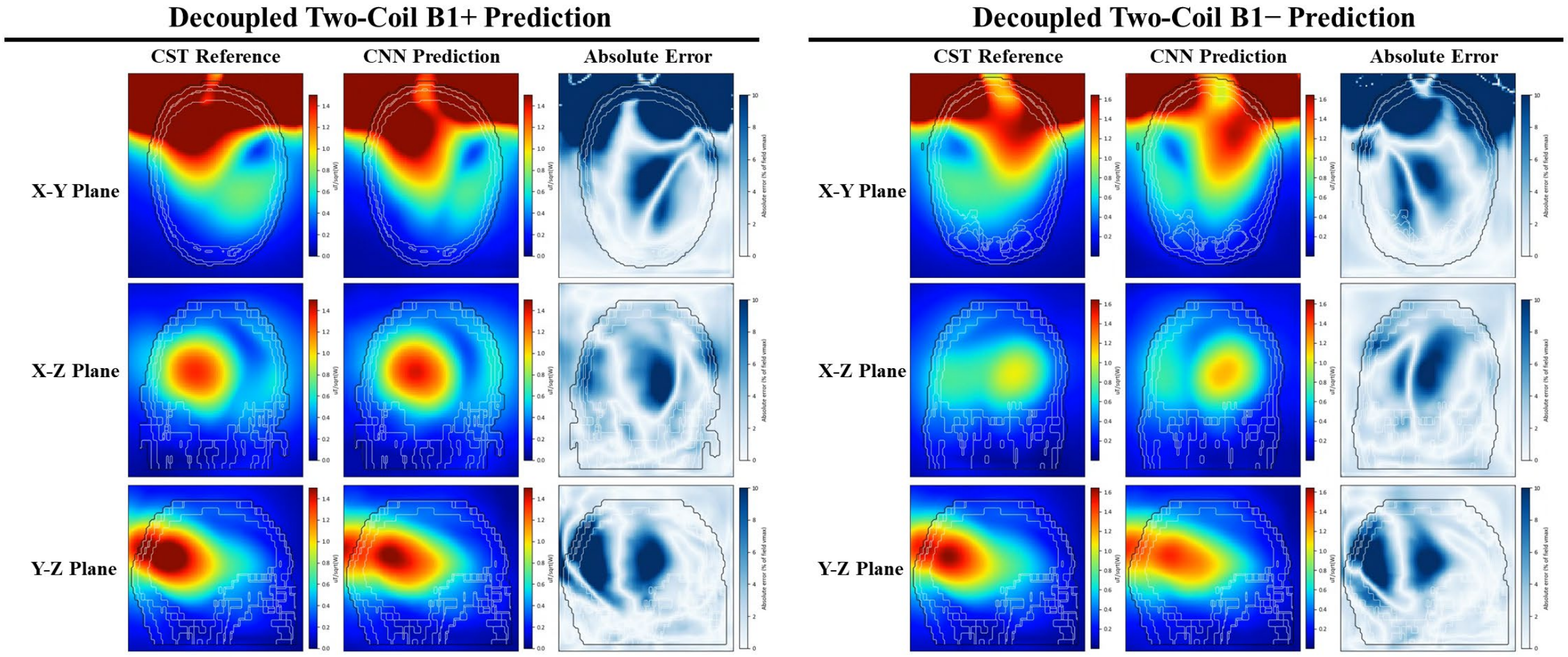

***Figure 7.*** *Decoupled two coil prediction results. CST reference maps, combined CNN predictions, and absolute error maps are shown for B1+ and B1− for the decoupled two coil case.*

## 4. Discussion

This study evaluated a three-dimensional CNN surrogate for predicting B1+ and B1− field maps normalized by the square root of accepted power from RF coil configuration parameters and phantom electrical property information. Validation and 500 case test results showed close agreement with CST reference fields within the evaluated Hugo head dataset. Together with matched B1 maps and error maps, these results demonstrate the feasibility of predicting spatial RF field distributions rather than only scalar coil performance measures.

RF B1 distributions exhibit strong spatial correlation and can change rapidly near conductors and tissue boundaries. The 3D U-Net architecture provides a means of representing both local and larger scale field patterns, while FiLM allows coil position and operating frequency to influence the predicted distribution. The lower error relative to the pointwise MLP suggests that preserving the three-dimensional spatial organization of the RF field is beneficial for this prediction task.

The phantom property channels are also an important part of the model input. In the present dataset, these maps did not vary between cases because the same Hugo head phantom was used throughout. Their inclusion therefore should not be interpreted as demonstrated generalization across different anatomies. Instead, the body mask, relative permittivity, and conductivity maps provide a direct framework for future training with different head models and tissue property distributions.

The decoupled two coil experiment provides an exploratory test of whether single coil predictions can be combined in a simple multi element setting. The high pooled correlations indicate that the overall field pattern and brain ROI distribution were largely preserved, but the full volume error was substantially higher because regions of high RF field strength near the coil elements were underestimated. Because the current model predicts B1 magnitude only and the two-coil comparison used magnitude map superposition, this result should be regarded as exploratory. General transmit array prediction will require complex B1 information, relative phase, and explicit treatment of interelement coupling.

The main practical advantage of the trained model is the reduction in field calculation time during RF coil design screening. A complete CNN prediction required 3.17 ± 0.16 s per configuration, whereas a CST field simulation on the same workstation typically required approximately 20 to 30 min. Because the CST estimate excludes coil tuning and model preparation, this comparison is conservative with respect to the overall RF coil design workflow. The surrogate is therefore well suited to rapid screening of candidate coil positions and operating conditions, while final designs should continue to be evaluated with full electromagnetic simulation and appropriate RF safety analysis.

Several limitations remain. First, the present dataset used one Hugo head phantom, one circular surface coil geometry, and a defined range of coil positions and operating frequencies; generalization beyond these conditions has not been established. Second, the prediction targets were B1 magnitude maps and did not include phase, which limits direct application to coherent multi element transmit combinations. Third, the decoupled two coil analysis assumed negligible interelement coupling and used magnitude map superposition. Fourth, the current evaluation is simulation based, and experimental validation with bench measurements or MRI B1 mapping is needed before practical deployment. Finally, the timing comparison reflects the specific hardware and workflow used in this study and should not be interpreted as a universal speedup factor.

Future work should evaluate additional anatomical models, different RF coil geometries, complex B1 information, and coupled array configurations, together with experimental comparison using bench measurements or MRI B1 mapping. RF focused evaluation measures, including depth dependent B1 error, peak B1 error, and regional uniformity, could complement voxelwise RMSE and MAE and provide a more direct connection to RF coil design performance.

## 5. Conclusion

A 3D FiLM residual U-Net was developed to predict B1+ and B1− field maps from RF coil configuration parameters and phantom electrical property information. In the Hugo head dataset, the CNN achieved a validation full volume RMSE of 0.0975 and a brain ROI RMSE of 0.0281. Across 500 test cases, the mean full volume RMSE and brain ROI RMSE were 0.0955 and 0.0255, respectively. The pointwise MLP baseline produced higher errors, supporting the benefit of preserving the three-dimensional RF field distribution in the proposed CNN prediction model. Complete CNN prediction required $3.17 \pm 0.16$ s per single coil case compared with approximately 20 to 30 min for conventional numerical field simulation on the same workstation. The decoupled two coil evaluation preserved the overall spatial field pattern but underestimated $B_1$ magnitudes in regions of high RF field strength near the coil elements. These results demonstrate the feasibility of rapid CNN prediction of MRI RF B1 field distributions within the evaluated coil and loading conditions.